# Equilibrium thermodynamics across continuous spectral dimensions

Ran Huang

Centre of Biomedical Engineering and Technology
Yiwu Research Institute of Fudan University, Yiwu 322000, China

## Abstract

To compare equilibrium systems across spectral dimensions, we construct a smooth family of nonnegative lattice dispersions for $D > 0$ that recovers the nearest-neighbor spectrum at each positive integer. We prove free-energy limits for spherical and collective interactions, a local $O(n)$ model at large $n$, and ideal bosons. The first two inverse spectral moments give thresholds at $D = 2$ and $D = 4$. As $D \to 4$ and $\theta = \left(T - T_c(D)\right)/T_c(D) \downarrow 0$, the dimension derivative of the log spherical susceptibility or ideal-boson density response, taken at fixed $\theta$ and divided by $\log(1/\theta)$, tends to $F'(x)/\left(2F(x)\right)$. Here $x = (D - 4)\log(1/\theta)/2$ and $F(x) = \int_0^1 e^{-xu}\,\mathrm{d}u$. At $x = 0$ the limit is $-1/4$. Finite-energy spectral deformations can change the regular dimension curvature while preserving this crossover. For nearest-neighbor Ising ferromagnets, the free energy per site has strictly negative second differences across integer dimensions, with a leading plaquette term at zero field and high temperature. In a repulsive mean-field Bose gas, the same mass crossover coexists with a finite density response.

## 1 Introduction

Low-energy modes become increasingly important as a system approaches a continuous transition. Two spectra can have the same growth of the number of modes near zero and still distribute their remaining states differently. Their critical temperatures can then differ. We ask what happens when the low-energy growth law itself is varied, with the two systems compared at the same fractional distance from their respective transitions.

The spectral dimension gives a way to express this question without assigning a noninteger number of coordinates to a finite configuration. Alexander and Orbach related the low-frequency density of states to diffusion on fractals [1]. Subsequent work established geometric universality for Gaussian systems and a role for spectral dimension in photon thermodynamics [2, 3]. For the spherical model, the original exact solution, the analysis of critical temperatures as functions of dimension, and extensions to graphs provide the relevant fixed-dimension results [4, 5, 6]. Spectral criteria for Bose condensation also account for spectral sectors of vanishing bulk weight that can lie below the bulk spectral edge [7]. We work with the spectral edge at zero and state conclusions about bulk saturation.

Figure 1 compares an ideal Bose gas and a zero-field spherical model with the same spectrum at each dimension. Both can order at positive temperature once $D > 2$. At a common fixed temperature, condensation and spontaneous magnetization set in at different dimensions in this example. Their heat capacity is continuous at the transition for $2 < D \leq 4$ and jumps for $D > 4$.

The marginal dimension $D = 4$ illustrates why a joint comparison requires care. At fixed $2 < D < 4$, the normal spherical mass vanishes as a power of the reduced temperature. At $D = 4$ it carries a logarithmic correction, and for $D > 4$ the response is governed by a finite second inverse spectral moment [6, 8]. When the variation in $D$ is of order $1/\log(1/\theta)$, the three regimes arise within a single limit. The coefficient of the resulting dimension response is the main observable of the paper.

We first specify a positive spectral family with exact integer checkpoints. We then derive the thermodynamic limits from the actual finite-volume partition functions. The estimates apply to a fixed-length spherical field, to a continuous family of collective potentials, and to convex local $O(n)$ potentials in the large-component limit. The latter comparison builds on the connection between vector and spherical models [9, 10]. A shared mass equation then yields the same normalized crossover for the classical susceptibility and the ideal-boson density response. Section 6.3 shows how continuous spectral curvature depends on the chosen family and proves strict integer-dimensional concavity for the Ising free energy at fixed temperature, field, and bond coupling.

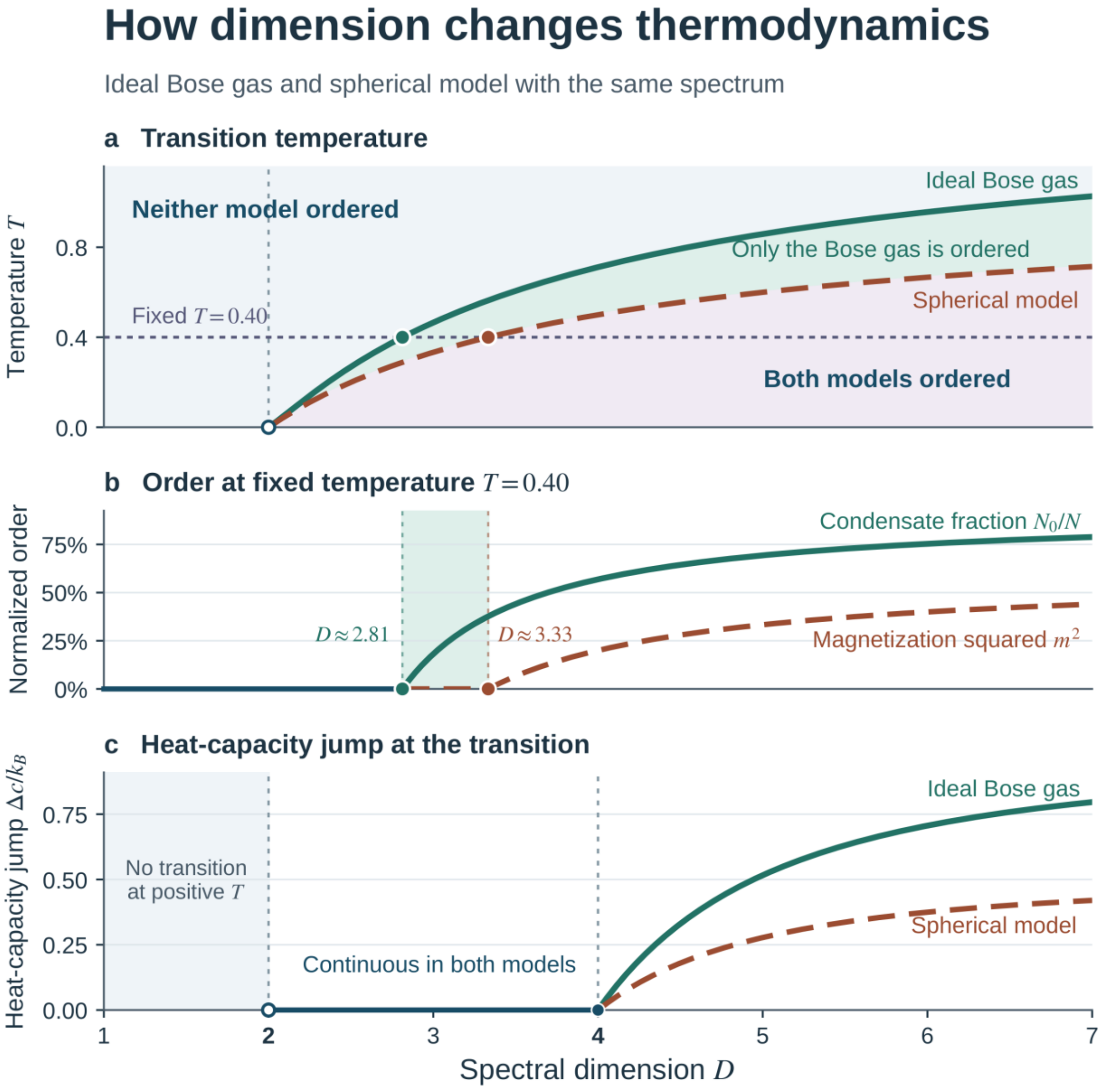

Figure 1. Both models have the same two spectral thresholds. Solid green curves show the ideal Bose gas and dashed brown curves the spherical model. (a) Positive transition temperatures first occur above $D = 2$. (b) At $T = 0.40$, the condensate fraction $N_0/N$ and the squared spontaneous magnetization $m^2$ become positive at different dimensions. (c) At each model’s transition, $\Delta c = c(T_c^-) - c(T_c^+)$ is zero for $2 < D \leq 4$ and positive for $D > 4$. Heat capacity is per particle for the gas and per site for the spherical model. The same unit energy band is used with Bose density $\rho = 1$ and spherical constraint $q_* = 1$. See Appendix C.3.

## 2 Positive spectra at continuous dimension

We use fixed units of energy and set $k_B = 1$. A finite system has $M$ sites or modes, a real symmetric nonnegative operator $L_{M,D}$, and a normalized eigenvalue measure $\nu_{M,D}$. Its constant vector is a zero mode. The spectral edge is at zero, and for each $D > 0$ we assume $\nu_{M,D}$ tends weakly to a probability measure $\nu_D$. The spectra lie in a bounded interval locally uniformly in $D$. Define

$$K_D(s) = \int_0^\infty e^{-s\lambda}\, \mathrm{d}\nu_D(\lambda), \qquad K_D(s) = A(D)s^{-D/2} + R_D(s), \qquad A(D) > 0. \tag{1}$$

Here $s$ is a heat-trace parameter. The exponent in (1) defines the spectral dimension $D$. This definition specifies a property of the low-energy spectrum. The finite-volume carrier can be an ordinary integer-dimensional lattice with nonlocal quadratic couplings. Free energies are per site, with the energy reference fixed throughout.

**Definition 2.1 (Regular spectral family).**

*On each compact subset of* $D > 0$*, we require* $A$ *to be* $C^2$ *and* $\nu_D$ *to act* $C^2$*-smoothly on* $C^2$ *spectral test functions, with locally bounded derivatives in that test norm. For some* $\varepsilon > 0$ *depending on the compact subset,*

$$|\partial_D^j R_D(s)| \leq C s^{-D/2-\varepsilon}(1 + \log s)^j, \qquad s \geq 1, \qquad j = 0,1,2. \tag{2}$$

Probability normalization gives $\partial_D^j K_D(s) = O(s)$ for $j = 1,2$ as $s \downarrow 0$. Indeed, one can subtract the constant test function from $e^{-s\lambda}$ before applying the derivative. A bound used below is $\nu_D([0,t]) \leq eK_D(1/t)$. In particular, $\nu_D$ has no zero atom. The algebraic heat-trace tail excludes a positive spectral gap, and $\int |\log\lambda|\, \mathrm{d}\nu_D$ is finite. The power-law regularity in (2) specifies the class in which we prove the dimension response.

**Theorem 2.2 (A family with exact integer spectra).**

*There is a regular spectral family on* $D > 0$ *realized by nonnegative Fourier multipliers on finite periodic lattices. At each positive integer* $d$*, its spectrum is that of the nearest-neighbor lattice Laplacian in* $d$ *dimensions, in the same energy units. In particular,*

$$K_d(s) = [e^{-2s}I_0(2s)]^d, \qquad A(d) = (4\pi)^{-d/2}. \tag{3}$$

*Proof.* The construction first assigns a contribution $a \geq 0$ to one lattice direction. Take a smooth switch $w(a)$ with $w = 0$ on $[0,1/3]$ and $w = 1$ on $[2/3,\infty)$, and put $u = |k|/\pi$ for $-\pi \leq k \leq \pi$. The directional dispersion is

$$E_a(k) = 4[\left(1 - w(a)\right)u + w(a)\sin(\pi u/2)]^{2/a} \quad (a > 0), \qquad E_0(k) = 0. \tag{4}$$

For $d \leq D \leq d + 1$ with $d \geq 1$, use $d$ copies of $a = (D - b)/d$ and one copy of $b = \left(D/(d + 1)\right)\eta(D - d)$. Here $\eta$ is smooth, is zero near 0 and one near 1, and takes values in $[0,1]$. For $0 < D \leq 1$, use a single contribution $D$. A direction with zero contribution can be dropped. We take the finite-volume eigenvalues by summing the directional dispersions on the periodic Fourier mesh. The constant mode has value zero and the empirical spectral measures converge by Riemann summation. Near a positive integer $d$, the constructions from the two sides use the same $d$ active contributions $D/d$. At $D = d$, $E_1(k) = 2 - 2\cos k$, which gives (3).

For completeness, the directional heat trace and its leading coefficient are

$$k_a(s) = \int_0^1 e^{-sE_a(\pi u)}\, \mathrm{d}u, \qquad c_a = \frac{\Gamma(1+a/2)}{4^{a/2}[1-w(a)+(\pi/2)w(a)]}, \qquad k_0 = c_0 = 1. \tag{5}$$

For $a$ bounded away from zero, write $z = \left(1 - w(a)\right)u + w(a)\sin(\pi u/2)$. The inverse Jacobian near zero equals $[1 - w(a) + (\pi/2)w(a)]^{-1} + O(z^2)$, with the same order after up to two parameter derivatives locally. Integration against $e^{-4sz^{2/a}}$ gives $k_a(s) = c_a s^{-a/2} + O\left(s^{-3a/2}\right)$. Differentiation with respect to $a$ inserts at most one logarithm per derivative. A cutoff at a fixed small $u$ leaves an exponentially small contribution from the rest of the interval. For $0 < a \leq 1/3$, direct substitution gives

$$k_a(s) = \Gamma(1 + a/2)(4s)^{-a/2} - \frac{a}{2}(4s)^{-a/2} \int_{4s}^\infty v^{a/2-1}\, e^{-v}\, \mathrm{d}v. \tag{6}$$

The error and its first two derivatives are exponentially small uniformly down to $a = 0$. Smoothness on test functions at $a = 0$ also follows from the identity

$$\int_0^1 \varphi\left(4u^{2/a}\right) \mathrm{d}u = \varphi(0) + \frac{a}{2}\int_0^1 [\varphi(4v) - \varphi(0)]\, v^{a/2-1}\, \mathrm{d}v. \tag{7}$$

The bracket is $O(v)$, which controls the logarithms under differentiation. The normalized heat trace of the sum of dispersions is the product of the directional heat traces. The sum of their exponents is $D/2$, and $A(D)$ is the product of the $c_a$. Equations (5)–(7) and the common local construction at the integers establish Definition 2.1.

▫

Fractional powers of discrete Laplacians give related ways to vary low-energy behavior [11]. The directional construction above also specifies how to pass smoothly between consecutive integer spectra and control parameter derivatives at the points where a direction is activated.

# 3 Thermodynamic limits from positive weights

The limiting spectrum determines two functions of the mass $r \geq 0$ that will enter the variational formulas.

$$J_D(r) = \int \log(\lambda + r)\,\mathrm{d}\nu_D(\lambda), \qquad G_D(r) = \int \frac{\mathrm{d}\nu_D(\lambda)}{\lambda + r}. \tag{8}$$

The logarithmic integral is finite at zero by Section 2. We allow $G_D(0) = +\infty$. With $r > 0$, an unconstrained real Gaussian field has exact limiting free energy $T[J_D(r) - \log(2\pi T)]/2$, by Gaussian integration and weak convergence of the spectrum. The next result treats constraints and nonlinear interactions.

## 3.1 Classical fields and spherical constraints

For $x \in \mathbb{R}^M$, write $q = \| x \|^2/M$ and $m = M^{-1}\sum_i x_i$. Let $U(q, m)$ be continuous on $q \geq m^2$ and obey $U(q, m) \geq cq - C$ for some $c > 0$. At fixed external field $h$, consider

$$H_M(x) = 1/2\, x^{\mathsf{T}} L_{M,D} x + MU(q, m) - Mhm, \qquad Z_M = \int_{\mathbb{R}^M} e^{-H_M(x)/T}\,\mathrm{d}x. \tag{9}$$

**Theorem 3.1 (Classical variational limit).**

*For $T > 0$ and any fixed $D, h$ under Section 2’s spectral assumptions, set*

$$S_{T,D}(v) = \inf_{r \geq 0} \left[ \frac{rv}{2T} + \frac{1}{2}\log(2\pi T) - \frac{1}{2} J_D(r) \right], \qquad v > 0. \tag{10}$$

*The thermodynamic limit of (9) is*

$$f_U = \lim_{M \to \infty} -\frac{T}{M} \log Z_M = \inf_{q > m^2} \{U(q, m) - hm - T S_{T,D}(q - m^2)\}. \tag{11}$$

*If the radius is fixed at $q = q_* > 0$, the same formula holds with the infimum restricted to $m^2 < q_*$ and with the chosen radius normalization. Normalizing the spherical surface to total mass one adds $T\log(2\pi e q_*)/2$ to the limit for the delta-shell measure.*

The proof of Theorem 3.1 is given in Appendix A. The key issue is the saddle at $r = 0$. A positive mass permits a Gaussian concentration argument. At the boundary, the same lower bound can be obtained by putting the remaining norm into a mode with energy tending to zero. This accounts for the flat part of $S_{T,D}$ when $G_D(0)$ is finite. In detail, $S_{T,D}{}'(v) = r/(2T)$ when $v = TG_D(r)$ has a positive solution. For $v \geq TG_D(0)$, the infimum occurs at $r = 0$ and the value is independent of $v$.

## 3.2 Local interactions at large component number

The preceding limit also controls a local interaction. Let $L_{M,D}$ be translation invariant and put $n$-component real spins $\phi_i$ on its periodic lattice. Let $U$ be $C^2$, strictly convex, confining, and have bounded second derivative. Assume it has a minimum at $q_* > 0$ with $U''(q_*) > 0$. The Hamiltonian and free energy per site per component are

$$\begin{aligned} H_{M,n}^{\mathrm{loc}} &= \frac{1}{2}\sum_{\alpha=1}^{n} \left(\phi^{(\alpha)}\right)^{\mathsf{T}} L_{M,D} \phi^{(\alpha)} + n \sum_{i=1}^{M} U\left(\frac{\|\phi_i\|^2}{n}\right) - h\sqrt{n} \sum_{i=1}^{M} \phi_{i,1}, \\ f_{M,n}^{\mathrm{loc}} &= -\frac{T}{Mn} \log Z_{M,n}^{\mathrm{loc}}. \end{aligned} \tag{12}$$

**Theorem 3.2 (Large-component comparison).**

*Under these assumptions, the joint limit of $f_{M,n}^{\mathrm{loc}}$ as $M,n \to \infty$ is (11) with $U = U(q)$. At fixed $n$, the bulk lower bound is $f_U$, and the bulk upper bound is*

$$f_U + \frac{\|U''\|_\infty}{n}(v^2 + 2m^2 v). \tag{13}$$

*Here $v = TG_D(r)$ and $m$ are evaluated at the limiting saddle, with the ordered-state choice $r = 0$, $v = TG_D(0)$ when needed. The bounds refer to the volume liminf and limsup.*

*Proof.* Convexity bounds the local potential below by $MnU((Mn)^{-1}\sum_i \|\phi_i\|^2)$. The resulting collective model has the spectrum of $L_{M,D}$ repeated $n$ times and the field along one zero mode. Theorem 3.1 therefore supplies the lower bound, also along joint sequences. For the upper bound, take a Gaussian trial state with covariance $T(L_{M,D} + rI)^{-1}$ in each component and mean $\sqrt{n}\,m$ in the first component at each site. Translation invariance gives a common on-site variance $v_M$ with $v_M \to v$ at positive $r$. The squared spin length divided by $n$ has mean $v_M + m^2$ and variance $(2v_M^2 + 4m^2 v_M)/n$. Taylor’s inequality bounds its potential average by its value at the mean plus $\|U''\|_\infty$ times half the variance.

The quadratic energy and entropy of the trial state give

$$U(v_M + m^2) - hm - 1/2\, r v_M + T/2\left[J_{M,D}(r) - \log(2\pi T)\right], \qquad J_{M,D}(r) = \int \log(\lambda + r)\, \mathrm{d}\nu_{M,D}. \tag{14}$$

The Gibbs variational inequality adds the variance error above to (14). At the disordered or nonzero-field saddle the leading value equals $f_U$. At an ordered zero-field saddle take the volume limit first at $r > 0$ in the trial bound and then let $r \downarrow 0$. The bound approaches the same $f_U$ with finite $v$. This yields (13). It also bounds any joint limsup by $f_U$ after $n \to \infty$, since a single fixed positive trial mass can approximate the boundary value arbitrarily closely.

▫

### 3.3 Ideal bosons and a density interaction

For a fixed particle density $\rho$, the mass is $r = -\mu \geq 0$. The limiting grand potential and canonical free energy are

$$\begin{aligned} \omega_{\mathrm{B}}(T,r,D) &= T\int \log\left(1 - e^{-(\lambda+r)/T}\right) \mathrm{d}\nu_D(\lambda), \\ f_{\mathrm{B}}(T,\rho,D) &= \sup_{r \geq 0}\{\omega_{\mathrm{B}}(T,r,D) - r\rho\}. \end{aligned} \tag{15}$$

The endpoint $r = 0$ in (15) is a limit of the bulk grand potential. At finite volume the zero mode gives a divergent grand partition function at unit fugacity. For $z = e^{-r/T} < 1$, the generating function for the canonical partition functions is a finite product of geometric series. It gives the upper bound on the canonical exponential rate. Under the associated product of geometric occupations the particle number concentrates at its bulk mean. For a fugacity with mean density below $\rho$, select a typical particle number and add the missing particles to a zero mode to obtain the matching lower bound. Appendix A takes the endpoint limit explicitly. This is a bulk free-energy statement, with no assumption on how the condensate is apportioned among a small number of low modes.

A repulsive density interaction $gN^2/(2M)$ with $g > 0$ contributes exactly $g\rho^2/2$ to the canonical free energy. It is the imperfect Bose gas interaction [12, 13]. This example will show how an interaction modifies the measured response while preserving a mass equation.

## 4 Critical loci and the lower spectral threshold

For the classical phase diagram let $U$ depend on $q$ only and satisfy the hypotheses of Theorem 3.2, or fix $q = q_*$ in the hard spherical model. We use $q(r)$ for the solution of $2U'(q) = r$, with $q(r) \equiv q_*$ for the hard constraint. Only the branch $q(r) \geq q_*$ is used. It is continuously differentiable near $r = 0$, with $q'(0) = [2U''(q_*)]^{-1}$ in the soft case.

At a positive mass the governing equations are

$$m = \frac{h}{r}, \qquad q(r) = TG_D(r) + m^2. \tag{16}$$

To see that the positive solution minimizes (11), use the supporting affine function to the concave $S_{T,D}$ at $q - m^2 = TG_D(r)$. The resulting lower bound for the free-energy objective separates into $U(q) - rq/2$ and $rm^2/2 - hm$ plus a constant. Equation (16) minimizes both parts and gives equality. For $h \neq 0$, the right-hand side decreases strictly with $r$ from infinity to zero, while $q(r)$ is nondecreasing and positive. In the soft case, if $U'$ has a finite upper limit, use the inverse branch up to that limit, where $q(r)$ tends to infinity. This yields a unique positive mass. The same argument at $h = 0$ gives a positive solution exactly when $TG_D(0) > q_*$.

At zero field and $TG_D(0) \leq q_*$, equation (11) is minimized by $q = q_*$ and $|m| \leq \sqrt{q_* - TG_D(0)}$. Indeed, $U$ is minimal and $S_{T,D}$ is saturated throughout this interval. A positive field tending to zero selects its upper endpoint. Thus the transition temperature and spontaneous order parameter are

$$T_c^{\mathrm{S}}(D) = \frac{q_*}{G_D(0)}, \qquad m_+(T,D)^2 = q_*\left[1 - T/T_c^{\mathrm{S}}(D)\right] \quad \left(0 < T < T_c^{\mathrm{S}}\right). \tag{17}$$

The formula for $T_c^{\mathrm{S}}$ is read as zero when $G_D(0) = +\infty$. In the normal zero-field phase, the susceptibility is exactly $X_{\mathrm{S}} = 1/r$.

For ideal bosons define the density at effective mass $r$ and its saturated value by

$$\begin{aligned} \rho(T,r,D) &= \int \frac{\mathrm{d}\nu_D(\lambda)}{\exp((\lambda+r)/T)-1} = \sum_{j\geq 1} e^{-jr/T} K_D(j/T), \\ \rho_c(T,D) &= \rho(T,0,D). \end{aligned} \tag{18}$$

For $D > 2$, $\rho_c(T,D)$ increases continuously from zero to infinity as $T$ increases. Strict increase follows from the occupation function, the low-temperature limit from $\rho_c \leq TG_D(0)$, and the high-temperature limit from $\rho_c/T \to G_D(0) > 0$. Thus $T_c^{\mathrm{B}}(D)$ is the unique root of $\rho_c(T_c,D) = \rho$ at fixed $\rho > 0$. Above it the canonical optimizer in (15) has $r > 0$. Below it the optimizer is $r = 0$. With $r > 0$ write $X_{\mathrm{B}} = \partial_\mu \rho = -\partial_r \rho$, the density response to chemical potential at fixed temperature.

**Proposition 4.1 (Lower threshold and phase-line slope).**

*A positive transition temperature exists in (17) and (18) exactly for $D > 2$. For a regular family across $D = 2$, as $D \downarrow 2$ from above,*

$$T_c^{\mathrm{S}}(D) \sim \frac{q_*}{2A(2)}(D-2), \qquad T_c^{\mathrm{B}}(D) \sim \frac{\rho}{2A(2)}(D-2). \tag{19}$$

*Proof.* The two thresholds follow from the integral $G_D(0) = \int_0^\infty K_D(s)\,\mathrm{d}s$ and the summability in (18). For $D = 2 + \delta$, the part $s \geq 1$ of the integral equals $2A(D)/\delta + O(1)$ by (2). For the Bose gas the saturation density at any fixed positive $T$ diverges as $D \downarrow 2$; hence $T_c^{\mathrm{B}} \to 0$. For $T \leq 1$ and $D$ just above 2, termwise use of (1) gives

$$\rho_c(T,D) = A(D)T^{D/2}\zeta(D/2) + O\left(T^{D/2+\varepsilon}\zeta(D/2+\varepsilon)\right). \tag{20}$$

Setting $T = T_c^{\mathrm{B}}(D)$ and using $\zeta(1+\delta/2) \sim 2/\delta$ proves (19), since $\delta \log \delta \to 0$. All derivatives of $T_c$ used below are taken near $D = 4$, where $G_D(0)$ and $\rho_c(T,D)$ are smooth under Definition 2.1. A positive $\partial_T \rho_c$ there gives the Bose critical curve by the implicit function theorem.

▫

At $D = 2$, the low-temperature normal mass vanishes essentially. For the spherical models $T\log(1/r) \to q_*/A(2)$ as $T \downarrow 0$. Indeed $G_2(r) = A(2)\log(1/r) + O(1)$. For Bose particles $\rho = -A(2)T\log\left(1 - e^{-r/T}\right) + O(T^{1+\varepsilon})$, by the same heat-trace sum with its fugacity. Hence $T\log(T/r) \to \rho/A(2)$.

# 5 Critical crossover through $D = 4$

The normal mass measures the distance to the spectral edge in both classes. The change of its resolvent at small mass is

$$
\begin{aligned}
\Delta_D(r) &= G_D(0) - G_D(r) = \int_0^\infty (1 - e^{-rs})\, K_D(s)\, \mathrm{d}s, \\
I_{2,D}(r) &= \partial_r \Delta_D(r) = \int_0^\infty s\, e^{-rs} K_D(s)\, \mathrm{d}s.
\end{aligned}
\tag{21}
$$

At fixed $D > 2$, the first expression has the following leading forms. Write $p = D/2$.

$$
\Delta_D(r) \sim \begin{cases}
A(D) \frac{\Gamma(2-p)}{p-1} r^{p-1}, & 1 < p < 2, \\
A(4) r \log(1/r), & p = 2, \\
r I_{2,D}(0), & p > 2.
\end{cases}
\tag{22}
$$

The first case follows by substituting $u = rs$ in the large-$s$ integral and integrating $(1 - e^{-u})u^{-p}$ by parts. In the third case $(1 - e^{-rs})/r \leq s$ gives dominated convergence. The middle case is included in the uniform estimate below. These fixed-$D$ forms explain the familiar three mass laws, but also show why differentiation in a neighborhood of $D = 4$ requires a joint limit.

**Lemma 5.1 (Uniform small-mass moments).**

*Let $L = \log(1/r)$, $y = (D/2 - 2)L$, and $F(y) = \int_0^1 e^{-yu}\, \mathrm{d}u$. On every bounded $y$-interval, as $r \downarrow 0$,*

$$
\begin{aligned}
\Delta_D(r)/r &= A(D)LF(y) + O(1), \qquad I_{2,D}(r) = A(D)LF(y) + O(1), \\
\partial_D \Delta_D(r)/r &= 1/2\, A(D)L^2F'(y) + O(L), \qquad \partial_D I_{2,D}(r) = 1/2\, A(D)L^2F'(y) + O(L), \\
\partial_r I_{2,D}(r) &= O(r^{-1}).
\end{aligned}
\tag{23}
$$

*The $D$-derivatives are taken at fixed $r$.*

*Proof.* Split the integrals at $s = 1$ and $s = r^{-1}$. On the middle interval either kernel $(1 - e^{-rs})/r$ or $se^{-rs}$ can be replaced by $s$, with error bounded by $Crs^2$. Its integral against $s^{-p}$ is $O(1)$, since $r^{p-2} = e^{-y}$ is bounded. The small-$s$ contribution and the remainder from (2) are bounded as well. On the tail, the first kernel is at most $1/r$ and the second one has exponential damping. Their contributions are $O(1)$ by scaling $s$ with $r^{-1}$. The leading integral is

$$
\int_1^{r^{-1}} s^{1-p}\, \mathrm{d}s = L \int_0^1 e^{-yu}\, \mathrm{d}u.
\tag{24}
$$

The derivative of $s^{-p}$ inserts $-\log s/2$. The error estimates now grow at most as $O(L)$, including the contribution from differentiating $A(D)$. This gives the second line of (23) without differentiating an uncontrolled remainder. Finally, $\partial_r I_{2,D} = -\int s^2 e^{-rs} K_D(s)\, \mathrm{d}s$ is $O(r^{p-3}) = O(r^{-1})$ in this window.

▫

We compare the normal phases by setting $T = T_c(D)(1 + \theta)$ with $\theta > 0$. In the spherical problem, (16) becomes

$$
q_*\theta = T\Delta_D(r) + q(r) - q_*.
\tag{25}
$$

For the Bose problem subtract the density at mass $r$ from the saturated density at the same $T$. Define $b_T(z) = \left(e^{z/T} - 1\right)^{-1} - T/z$, continuously extended at zero. On the bounded spectral band, $b_T$ and its derivatives in $z, T$ are regular when $T$ stays near $T_c(4) > 0$. Then

$$
\begin{aligned}
\rho_c(T, D) - \rho &= T\Delta_D(r) + B(T, D, r), \\
B(T, D, r) &= \int \left[b_T(\lambda) - b_T(\lambda + r)\right] \mathrm{d}\nu_D(\lambda).
\end{aligned}
\tag{26}
$$

Here $B = O(r)$, $\partial_r B = O(1)$, and $(\partial_D)_\theta B = O(r)$ at fixed $r$ under Definition 2.1. The left side is $a_{\mathrm{B}}(D)\theta + O(\theta^2)$, where $a_{\mathrm{B}}(D) = T_c(D)\, \partial_T \rho_c(T_c(D), D) > 0$, and its fixed-$\theta$ dimension derivative is $O(\theta)$. In (25) the corresponding coefficient is $a_{\mathrm{S}} = q_*$.

**Theorem 5.2 (Dimension response in the marginal window).**

*Let $X$ denote $X_{\mathrm{S}}$ or $X_{\mathrm{B}}$, evaluated along its own normal state at $\theta > 0$. Put $\ell = \log(1/\theta)$ and $x = (D-4)\ell/2$. As $\theta \downarrow 0$, uniformly on bounded $x$-intervals,*

$$\frac{r\ell}{\theta} = \frac{a_{\mathrm{S,B}}(4)}{T_c(4)A(4)F(x)}\left[1 + O\left(\frac{\log \ell}{\ell}\right)\right], \tag{27}$$

$$\frac{(\partial_D)_\theta \log X}{\ell} = \mathcal{C}(x) + O\left(\frac{\log \ell}{\ell}\right), \qquad \mathcal{C}(x) = \frac{F'(x)}{2F(x)} = -\frac{1}{2}\frac{\int_0^1 u e^{-xu}\,\mathrm{d}u}{\int_0^1 e^{-xu}\,\mathrm{d}u}. \tag{28}$$

*The $T_c$ in each formula belongs to the corresponding model. The response is $-1/4$ at $x = 0$. Its two limiting values as $x \to -\infty$ and $x \to +\infty$ are $-1/2$ and $0$, respectively.*

*Proof.* First relate the two logarithmic variables. The normal mass tends to zero because the density or radius equation has a positive deficit at any fixed $r > 0$ near $D = 4$, while the reduced temperature tends to zero. When $D \to 4$ and $r \to 0$, $\Delta_D(r)/r \to \infty$, as seen by keeping any fixed finite segment of the integral in (21) and then growing the segment. For $p \geq 2 - \epsilon_0$ with some fixed $0 < \epsilon_0 < 1$, the heat-trace upper bound gives $\Delta_D(r) \leq Cr^{1-\epsilon_0}$. The two gap equations imply $cr \leq \theta \leq Cr^{1-\epsilon_0}$ near the joint limit. Consequently $L/\ell$ is bounded and $y = (D-4)L/2$ is bounded. Equation (23) in either gap equation improves this to $\theta \asymp rL$, so $L = \ell + O(\log \ell)$ and $y = x + O(\log \ell/\ell)$. Inserting these relations and $D - 4 = O(1/\ell)$ gives (27).

Differentiate the mass equation at fixed $\theta$. The derivative of its left side is $O(\theta) = O(rL)$. Derivatives of $T$, the regular residual, and the prefactors contribute $O(rL)$. The explicit dimension derivative $T\,\partial_D \Delta_D(r)$ contributes $TrA(D)L^2F'(y)/2 + O(rL)$, and the coefficient multiplying $(\partial_D)_\theta r$ is $TA(D)LF(y) + O(1)$. Therefore

$$-(\partial_D)_\theta \log r = \frac{LF'(y)}{2F(y)} + O(1). \tag{29}$$

For the spherical model this is the dimension derivative of $\log X_{\mathrm{S}}$. For the Bose gas $X_{\mathrm{B}} = TI_{2,D}(r) + O(1)$. Its explicit dimension derivative has leading term $TA(D)L^2F'(y)/2$. The dependence through $r$ gives at most $O(L)$ by $\partial_r I_{2,D} = O(r^{-1})$ and $(\partial_D)_\theta r = O(rL)$. Temperature derivatives and the derivatives of the regular term give at most $O(L)$. Dividing by the response itself proves the same leading derivative of $\log X_{\mathrm{B}}$. Replacing $y, L$ by $x, \ell$ with the estimates above proves (28).

$$\square$$

The normalized derivative resolves an order of limits. Taking a fixed-dimension critical exponent first gives different slopes on the two sides. The crossover retains the temperature and dimension scales simultaneously. The function $\mathcal{C}(x)$ grows monotonically because $\mathcal{C}'(x)$ is half the variance of $u$ under the probability density proportional to $e^{-xu}$ on $[0,1]$. Changing the spectral amplitude affects the mass prefactor in (27), while $\mathcal{C}$ is independent of that amplitude.

Figure 2 shows the directional dispersion used to vary the low-energy exponent and the resulting normalized crossover curve.

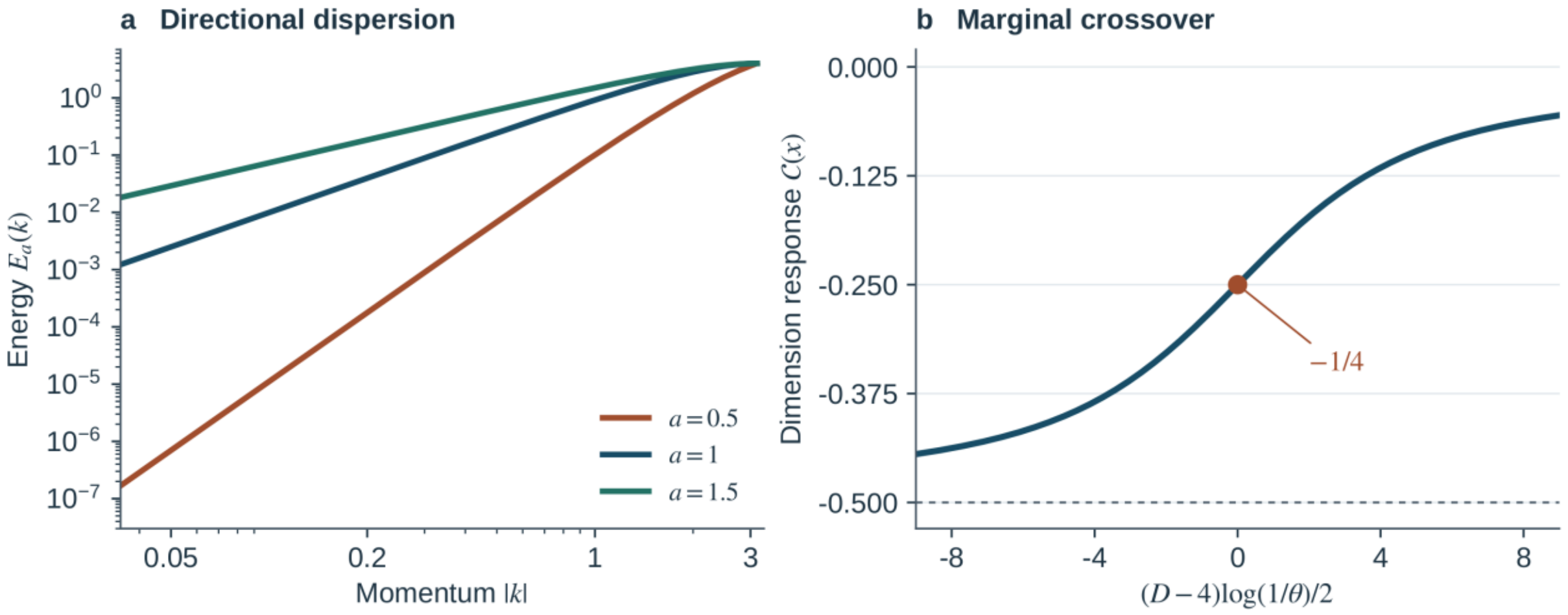

Figure 2. Continuous spectral dimension changes the population of low-energy modes and the way a critical response crosses the marginal dimension. Panel (a) uses the directional dispersion in (4). Changing a directional contribution $a$ changes the low-momentum exponent $2/a$. Panel (b) shows the analytic dimension-response curve $\mathcal{C}(x) = F'(x)/(2F(x))$ from Theorem 5.2. The marked value at $x = 0$ corresponds to $D = 4$.

# 6 Thermodynamic derivatives and their scope

## 6.1 The dimension-conjugate derivative

For a specified spectral family define $\Phi_D = (\partial_D f)$, holding $T, h$ in the classical case and $T, \rho$ in the Bose case. In a differentiable phase the usual free-energy differential extends by $\Phi_D \, \mathrm{d}D$. The derivatives in this differential and the Maxwell relations derived from it apply along the specified family. The fixed-$\theta$ derivative in Theorem 5.2 additionally moves the temperature with the critical curve.

The envelope property of (11) and (15) yields explicit expressions

$$\Phi_D^{\mathrm{S}} = -\frac{T}{2} \int_0^\infty e^{-rs} \frac{\partial_D K_D(s)}{s} \, \mathrm{d}s, \qquad \Phi_D^{\mathrm{B}} = -T \sum_{j=1}^{\infty} \frac{e^{-jr/T}}{j} \, \partial_D K_D(j/T). \tag{30}$$

The assumed classical potential is independent of $D$. For the first formula, use the integral representation of $\log(\lambda + r)$ with a fixed reference energy, then differentiate at fixed $r$. For the second, expand the logarithm in (15) at fixed $r$. Definition 2.1 controls these representations down to $r = 0$. For the classical ordered zero-field trajectory $\Phi_D^{\mathrm{S}}$ denotes the derivative restricted to $h = 0$.

## 6.2 Specific heat and the normal Hessian jump

At zero field or fixed density, use $c = -T \, \partial_T^2 f$ and the convention $\Delta c = c(T_c^-) - c(T_c^+)$. Below $T_c^{\mathrm{S}}$, (11) gives

$$f_{\mathrm{S},-} = U(q_*) + 1/2 \, T[J_D(0) - \log(2\pi T)]. \tag{31}$$

For the hard constraint, use its fixed radius and omit the constant $U(q_*)$. The normal free energy has the same form with $r = 0$ replaced by $r > 0$ and $U(q_*)$ replaced by $U(q(r)) - rq(r)/2$. Continuing the displayed ordered formula to $T > T_c$, then differentiating the difference, gives

$$\partial_T^2 \left( f_{\mathrm{S},+} - f_{\mathrm{S},-} \right) = \frac{G_D(r)^2}{2[q'(r) + T I_{2,D}(r)]}. \tag{32}$$

Indeed, the first temperature derivative of the difference is $[J_D(r) - J_D(0)]/2$ by stationarity, and $q(r) = T G_D(r)$ gives $r_T = G_D(r)/[q'(r) + T I_{2,D}(r)]$. For ideal bosons the canonical Legendre transform gives, at the positive mass, $f_{\mathrm{B},TT} = \omega_{\mathrm{B},TT} + \rho_T^2/X_{\mathrm{B}}$, with $\rho_T$ evaluated at fixed $r$. Below the transition $r = 0$ and $f_{\mathrm{B}} = \omega_{\mathrm{B}}(T, 0, D)$.

**Proposition 6.1 (Jump at $D > 4$).**

*For $D > 4$, the specific-heat jumps of the two models are*

$$\Delta c_{\mathrm{S}} = \frac{T_c G_D(0)^2}{2\left[q\prime(0)+T_c I_{2,D}(0)\right]}, \qquad \Delta c_{\mathrm{B}} = \frac{T_c[\partial_T \rho_c(T_c,D)]^2}{X_{\mathrm{B}}(T_c,0,D)}. \tag{33}$$

*For $2 < D \leq 4$ the jumps are zero. For a $C^1$ critical line and finite one-sided Hessians in the $D > 4$ region, the jump of the zero-field or fixed-density Hessian obeys*

$$\left[\nabla^2_{T,D} f\right]^+_- = \frac{\Delta c}{T_c} \begin{pmatrix} 1 & -T_c{}' \\ -T_c{}' & (T_c{}')^2 \end{pmatrix}, \qquad [Z]^+_- := Z(T_c^+) - Z(T_c^-). \tag{34}$$

*Proof.* In the spherical case the second inverse spectral moment is finite exactly for $D > 4$. In the Bose case $X_{\mathrm{B}}(T, r, D) = T I_{2,D}(r) + O(1)$ as $r \downarrow 0$, by (26). Equation (32) and the canonical correction then give (33). For the Hessian, $f_T$ and $f_D$ have the same limits on the two sides, by the variational envelopes and (30). Differentiating these two matching conditions tangentially along $T = T_c(D)$ shows the Hessian jump annihilates $(T_c{}', 1)^{\mathsf{T}}$. The jump is symmetric and its $TT$ entry is $\Delta c/T_c$, which determines (34).

▫

## 6.3 Curvature freedom, ferromagnetic concavity, and screening

There is a restriction on extending the integer spectra by multiplication. If $K_{D+E}(s) = K_D(s)K_E(s)$ for all positive $D, E, s$ and every $K_D$ is a normalized positive heat trace, then the one-dimensional spectral law has convolution roots of every order. If its support has width $B < \infty$, its $j$-fold root has width $B/j$, so independence bounds the original variance by $B^2/(4j)$. Letting $j \to \infty$ forces a point mass. This applies the classical bounded-support obstruction to infinite divisibility [14]. The nearest-neighbor band has nonzero variance. Appendix B also excludes the individual noninteger powers of its Bessel heat trace as positive spectral measures.

There is also no curvature law determined by $D$ and the integer spectra alone. To see the extent of the freedom, take a noninteger $D_0$, choose a nonnegative smooth $g_0$ supported away from zero and having positive $\nu_{D_0}$-integral, and map $\lambda$ to $\lambda + \alpha(D)g_0(\lambda)$. Take $\alpha$ supported away from the integers and so small in sup norm that the spectrum stays nonnegative. Then the integer spectra and the low-energy tail are preserved. If $\alpha(D_0) = \alpha'(D_0) = 0$, the change of $f_{DD}$ in a regular classical phase is exactly

$$\frac{T}{2}\alpha''(D_0)\int \frac{g_0(\lambda)}{\lambda+r}\, \mathrm{d}\nu_{D_0}(\lambda). \tag{35}$$

This follows by differentiating the spectral logarithm and using the stationarity of the mass and order parameter. A narrower bump in $D$ makes $\alpha''(D_0)$ arbitrarily large with either sign while leaving its amplitude small. Thus the sign of regular dimension curvature requires a model-family condition. The leading crossover in (28) survives the deformation because the low-energy data defining its class are unchanged.

A real-space comparison is possible at the integer dimensions when the couplings are ferromagnetic. Opening two perpendicular families of bonds in the same box gives a mixed derivative whose sign is fixed by the Griffiths–Kelly–Sherman (GKS) inequalities [15]. A single plaquette gives a volume-independent estimate of strictness.

**Proposition 6.2 (Strict concavity of the integer-dimensional ferromagnetic free energy).**

*Fix $0 < T < \infty$, $|H| < \infty$, and $J > 0$, and write $\beta = T^{-1}$. For $d \geq 1$, let $f_d^{\mathrm{Is}}(T, H; J)$ be the thermodynamic free energy per site of the nearest-neighbor Ising model on $\mathbb{Z}^d$ with uniform field $H$ and bond coupling $J$. Set $f_0^{\mathrm{Is}} = -T\log\left(2\cosh(\beta H)\right)$, the single-site free energy. For each integer $d \geq 0$, let $\varepsilon = \left[1 + \exp\left(2\beta(|H| + 2(d+2)J)\right)\right]^{-1}$. Then*

$$f_{d+2}^{\mathrm{Is}} - 2f_{d+1}^{\mathrm{Is}} + f_d^{\mathrm{Is}} \leq -\frac{\varepsilon^4}{2\beta}\left[\log\cosh(2\beta J)\right]^2 < 0. \tag{36}$$

*In particular*, $\left(f_2^{\mathrm{Is}} + f_4^{\mathrm{Is}}\right)/2 < f_3^{\mathrm{Is}} < 2f_2^{\mathrm{Is}} - f_1^{\mathrm{Is}}$.

*Proof.* By spin-flip symmetry we may take $H \geq 0$. Use a $(d+2)$-dimensional torus of side $L \geq 4$ and $M = L^{d+2}$ sites. The first $d$ directions have coupling $J$. The other two have couplings $s, t \in [0, J]$, and $B_s, B_t$ are the sums of $\sigma_x \sigma_y$ over the bonds in those two directions. For the free energy per site $F_L(s,t)$, differentiation gives

$$\partial_s \, \partial_t F_L(s,t) = -\frac{\beta}{M} \mathrm{Cov}(B_s, B_t) \leq 0.$$

The inequality holds term by term by GKS. At the corners of the coupling rectangle, every direction with zero coupling decouples its parallel layers. Thus $F_L(0,0)$, $F_L(J,0) = F_L(0,J)$, and $F_L(J,J)$ are the per-site free energies of the $d$-, $(d+1)$-, and $(d+2)$-dimensional tori of side $L$. For $d = 0$, the torus with $s = t = 0$ consists of independent sites and $F_L(0,0) = f_0^{\mathrm{Is}}$.

To retain strictness as $L \to \infty$, take independent replicas $\sigma, \tau$ and set $q_x = \sigma_x \tau_x$. For a site set $A$, write $\sigma_A = \prod_{x \in A} \sigma_x$ and $q_A = \prod_{x \in A} q_x$. Expanding $\mathbb{E}[(\sigma_A - \tau_A)(\sigma_B - \tau_B)]/2$ and conditioning on $q$ gives

$$\mathrm{Cov}(\sigma_A, \sigma_B) = 1/2 \; \mathbb{E}\left[(1 - q_A)(1 - q_B)\langle \sigma_{A \triangle B} \rangle_q\right],$$

where $A \triangle B$ is the symmetric difference. Given $q$, the couplings are $J_{xy}\left(1 + q_x q_y\right)$ and the fields are $H(1 + q_x)$. The conditional expectation is therefore nonnegative by GKS. Let $A = \{x, y\}$ and $B = \{x, z\}$ be perpendicular bonds, with $w$ the fourth vertex of their plaquette. On the event $q_x = 1, \; q_y = q_z = q_w = -1$, both factors $1 - q_A, 1 - q_B$ equal $2$. The path $y, w, z$ has couplings $2t, 2s$. Deleting all other bonds and fields only decreases $\langle \sigma_y \sigma_z \rangle_q$, so this expectation is at least $\tanh(2\beta s)\tanh(2\beta t)$.

The local field at any site in the unconditioned model is bounded in absolute value by $|H| + 2(d+2)J$, so the probability of either spin value conditional on all other spins is at least $\varepsilon$. After fixing $\sigma$, prescribing the four spins of $\tau$ that realize the event thus has probability at least $\varepsilon^4$. Each of the $M$ translates of this perpendicular bond pair contributes at least $2\varepsilon^4 \tanh(2\beta s)\tanh(2\beta t)$ to $\mathrm{Cov}(B_s, B_t)$. Integrating $\partial_s \, \partial_t F_L$ over $[0, J]^2$ gives the corner difference with the bound in (36). Its right-hand side is independent of $L$, so the bound survives the thermodynamic limit.

▫

At zero field the plaquette also gives the leading high-temperature coefficient. Put $u = \tanh(\beta J)$. On an even torus of side $L \geq 8$, the high-temperature expansion factors the partition function into $2^{L^d}(\cosh \beta J)^{dL^d}$ and the sum of $u^{|E|}$ over bond sets $E$ with even degree at every vertex. Every such set decomposes into even cycles. The four-bond sets are elementary squares, with $\binom{d}{2}$ per site, a count that is zero for $d = 0,1$. The convergent high-temperature cluster expansion gives the log coefficient and controls the remainder in the thermodynamic limit [16, Sec. 5.7.3]. Hence

$$-\beta f_d^{\mathrm{Is}}(T, 0; J) = \log 2 + d \log\cosh(\beta J) + \binom{d}{2} u^4 + O_d(u^6) \qquad (u \to 0).$$

The constant and single-bond terms cancel in the second difference, leaving

$$\beta\left(f_{d+2}^{\mathrm{Is}} - 2f_{d+1}^{\mathrm{Is}} + f_d^{\mathrm{Is}}\right) = -u^4 + O_d(u^6) \qquad (H = 0, \; u \to 0). \tag{37}$$

Writing $K = \beta J$, the right-hand side of (37) is $-K^4 + O_d(K^6)$. At $H = 0$, multiplying the upper bound in (36) by $\beta$ gives $-K^4/8 + O_d(K^5)$ as $K \downarrow 0$.

The plaquette count identifies the first contribution from loops spanning two lattice directions. Equations (36) and (37) compare integer-dimensional interacting models at a common coupling and field. The derivative in (35) is taken along a continuous spectral family.

Finally, the excitation mass and the measured response can separate under interaction. In the repulsive Bose model of Section 3.3, the effective chemical potential is $\mu - g\rho$, so the fixed-density normal mass still solves (26). Differentiation of $\mu = \mu_{\mathrm{eff}} + g\rho$ at fixed $T, D, g$ gives

$$X_g = \frac{X_{\mathrm{B}}}{1+gX_{\mathrm{B}}}, \qquad \frac{(\partial_D)_\theta \log X_g}{\ell} = \frac{(\partial_D)_\theta \log X_{\mathrm{B}}}{\ell(1+gX_{\mathrm{B}})}. \tag{38}$$

For fixed $g > 0$ the physical response tends to $1/g$ in the marginal window. If the coupling is taken to zero along a sequence with $g\ell \to \tau \geq 0$, holding $g$ fixed in each dimension derivative, the right-hand side tends to $\mathcal{C}(x)/[1 + \tau T_c(4)A(4)F(x)]$. The exact mean-field model thus identifies a concrete interaction condition that screens the unscreened universal response.

## 7 Independent numerical evaluation

We evaluated the construction and crossover by independent numerical routes. To check the microscopic interpolation, the one-direction integral in (5) was evaluated on several positive integer slices and compared with (3). On noninteger slices we compared $s^{D/2}K_D(s)$ with the product of the predicted coefficients $c_a$. The code uses a rescaled low-momentum variable at large $s$, where ordinary quadrature can miss a narrow peak. Over the integer samples, the maximum absolute difference was $2.8 \times 10^{-17}$. At $s = 10^7$, the largest relative tail discrepancy on the listed spectral slices was $2.6 \times 10^{-5}$ after rounding up.

For the classical response we used the probability spectra

$$\mathrm{d}\nu_D(\lambda) = wp\lambda^{p-1}\mathbf{1}_{(0,1)}(\lambda)\,\mathrm{d}\lambda + (1-w)\delta_{\lambda_0}(\mathrm{d}\lambda), \qquad p = D/2, \qquad w = 0.6. \tag{39}$$

A fixed-radius example with $\lambda_0 = 0.3$ and a soft example with $\lambda_0 = 0.8$ and $q(r) = 1 + r/2$ have the same leading heat law. We evaluated the differentiated mass equation using quadratures in $t = -\log\lambda$; this retains exponentially small masses through $L = \log(1/r)$. For the Bose check we used the continuum power-law density of states normalized so that $K_D(s) = s^{-D/2}$. The normal density is $T^p \mathrm{Li}_p\left(e^{-r/T}\right)$. We used multiprecision evaluation of this function and its order derivatives. At high energy the continuum occupations have exponential decay. Restricting the continuum law to a bounded low-energy band isolates the same singular term, with a smooth remainder from the high-energy part. This gives the continuum counterpart of (26).

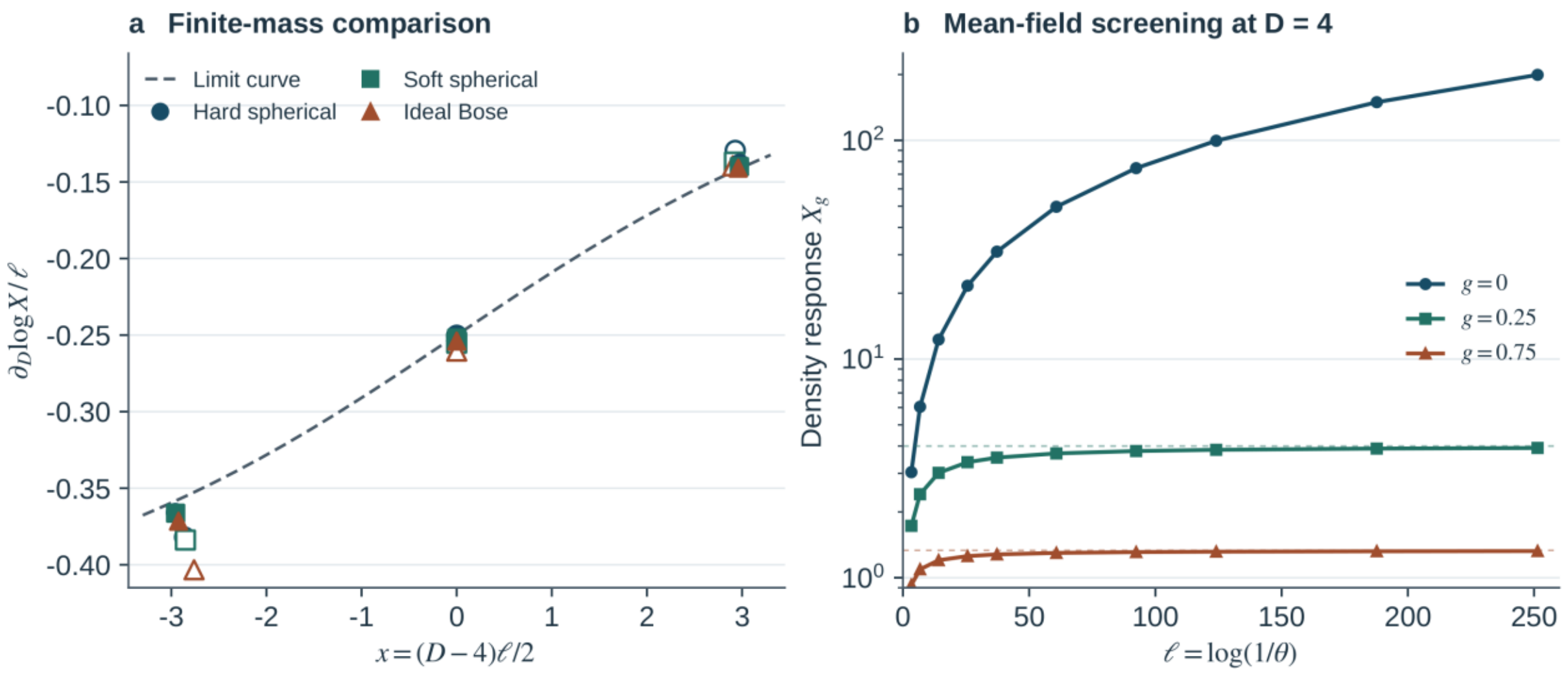

Figure 3. Numerical checks use spectra with different high-energy structure. Panel (a) compares $(\partial_D)_\theta \log X/\ell$, $\ell = \log(1/\theta)$, with the analytic curve evaluated at the actual $x = (D-4)\ell/2$ of each run. Open and filled symbols denote two values of $L = \log(1/r)$ for each model. Panel (b) uses the same continuum Bose evaluations at $D = 4$ and shows the density response with and without a repulsive mean-field coupling. Lines connecting symbols guide the eye. All numerics are deterministic and the data and code accompany the article.

The selected results in Table 1 use the dimension derivative at fixed reduced temperature. The convergence of the marginal coefficient is slow because $L - \ell$ is of order $\log\ell$. Figure 3 compares points with the analytic curve at their actual scaled coordinate instead of identifying $L$ with $\ell$ at finite mass.

Table 1. Selected numerical values at $D = 4$. The analytic limit of the normalized response is $-1/4$ in all three models.

| **Model** | $L = \log(1/r)$ | $(\partial_D)_\theta \log X/\ell$ |
| --- | --- | --- |
| Hard spherical | 512 | $-0.250664$ |
| Soft spherical | 512 | $-0.251958$ |
| Continuum ideal Bose | 256 | $-0.253870$ |

# 8 Discussion and conclusion

The main result comes from the accumulation of an inverse spectral moment over logarithmic scales. In the marginal window the middle range $1 \leq s \leq r^{-1}$ contributes the integral of $e^{-xu}$ over $0 \leq u \leq 1$. Varying the dimension inserts a factor proportional to $u$ on this same range. This accounts for the ratio in (28) and for the cancellation of the heat-trace amplitude. The result applies when the critical mass equation has a regular correction of order $r$, with controlled dimension derivatives. The local potential at large $n$ changes the finite part of the mass equation but preserves this condition.

The spectral construction uses a normalized lattice band and positive Boltzmann weights. Its dimension is defined by the heat trace, and the carrier and range of the quadratic couplings may change along the family. Geometry enters thermodynamics through both $A(D)$ and the rest of the spectrum. The finite-energy deformation in (35) changes the regular dimension curvature even when the low-energy data and the integer spectra are fixed. For the nearest-neighbor Ising ferromagnet, Proposition 6.2 gives a strict negative second difference across integer dimensions at fixed $T, H, J$. A plaquette gives the volume-independent bound in (36), and the plaquette count determines the leading zero-field high-temperature term in (37). The large-component proof concerns an equilibrium free-energy limit. Critical responses at a fixed finite component count require additional control of spatial correlations.

These results give a concrete comparison for equilibrium models with tunable low-energy spectra. Compare systems at equal reduced temperature, then measure the change in an observable when the low-energy exponent is varied. The common coefficient $-1/4$ at the marginal dimension and its crossover curve quantify the part fixed by low-energy scaling. The screened Bose response supplies the complementary check. It detects feedback between the measured density and the effective chemical potential even though the gap equation shares the same infrared singularity. Across these models, low-energy spectra determine how a critical singularity crosses dimensions, and the coupling between that singularity and the measured variable determines how it enters the observable response.

## Data and code availability

The accompanying archive contains the bilingual source, figure-generation scripts, numerical tables, and commands for rebuilding both articles. The numerical examples use only the spectra and formulas stated here.

# A Proofs of the thermodynamic limits

## A.1 Uniform spherical-shell rates

Write $e_M = M^{-1/2}(1, \ldots, 1)$, decompose $x = \sqrt{M}\, m e_M + y$ with $y \perp e_M$, and define the shell density

$$I_M(v) = \int_{e_M^\perp} e^{-y^\top L_{M,D} y/(2T)}\, \delta(\| y \|^2 - Mv)\, \mathrm{d}y, \qquad S_M(v) = M^{-1} \log I_M(v). \tag{40}$$

The delta denotes the Lebesgue density of the squared norm at $Mv$. For $v > 0$, rescale $y$ from the shell of squared radius $M$. The prefactor is $v^{(M-1)/2-1}$. The exponent changes by at most $MB|v_2 - v_1|/(2T)$ between two radii, where $B$ is an upper spectral bound. Consequently the $S_M$ are uniformly Lipschitz on each compact subinterval of $v > 0$. Estimating $M \int_{v-\epsilon}^{v+\epsilon} I_M(u)\mathrm{d}u$, followed by $\epsilon \downarrow 0$, therefore gives the pointwise shell rate.

For any $r > 0$, multiplying by $e^{-r\|y\|^2/(2T)}$ gives a Gaussian integral. It implies

$$M \int_{v-\epsilon}^{v+\epsilon} I_M(u)\,\mathrm{d}u \leq e^{Mr(v+\epsilon)/(2T)} (2\pi T)^{(M-1)/2} \underset{e_M^\perp}{\det}\left(L_{M,D} + rI\right)^{-1/2}. \tag{41}$$

Deleting the constant mode changes the log determinant divided by $M$ by $O(1/M)$ at fixed $r$. Taking the volume limit, letting $\epsilon \downarrow 0$, and minimizing over $r$ gives the claimed upper bound in (10).

Let $v_r = TG_D(r)$. In the Gaussian measure on $e_M^\perp$ with mass $r$, the normalized squared norm tends to $v_r$ in probability. Its variance is bounded by $2T^2/(Mr^2)$. When $v = v_r$, the Gaussian measure of the shell tends to one, and multiplying back by $e^{r\|y\|^2/(2T)}$ gives the matching lower bound in (41) with $v - \epsilon$ in the exponent. This covers the entire interval $0 < v < TG_D(0)$. If the endpoint is infinite, every finite radius falls into this interval.

Suppose now $v \geq TG_D(0) < \infty$. For fixed positive $r$, $v_r < v$. Remove one additional eigenvector with eigenvalue $\lambda_M \to 0$ from $e_M^\perp$. Such a vector exists because the limiting spectrum has mass in every interval starting at zero, and removing the constant vector is a rank-one change. The remaining Gaussian coordinates have normalized squared norm in $[v_r - \delta, v_r + \delta]$ with probability tending to one. Take $\delta$ and then the target shell width small compared with $v - v_r$. For every such choice of the remaining coordinates, the additional coordinate can fill the deficit into the target shell. It ranges over an interval of length of order $\sqrt{M}$ at fixed shell width. Its quadratic energy is at most $\lambda_M M(v + \epsilon)/2 = o(M)$. Thus the volume lower rate is at least

$$\frac{1}{2}\log(2\pi T) - \frac{1}{2}J_D(r) + \frac{r(v_r - \delta)}{2T} \tag{42}$$

after the volume limit. Letting $r \downarrow 0$ gives the boundary lower bound since $J_D(r) \to J_D(0)$ and $rv_r \to 0$. The derivative of the expression minimized in (10) has sign given by $v - TG_D(r)$, so its infimum is at $r = 0$ in this case. This completes the proof of $S_M(v) \to S_{T,D}(v)$ for all $v > 0$, with local uniform convergence from equi-Lipschitz continuity.

In (9), $q = v + m^2$, and the integration measure after the decomposition is $M^{3/2} I_M(v)\,\mathrm{d}m\,\mathrm{d}v$ with the remaining Gibbs factor. The norm-shell density without energy gives the upper bound $I_M(v) \leq \pi^{(M-1)/2}(Mv)^{(M-1)/2-1}/\Gamma\big((M-1)/2\big)$. It supplies an entropy upper rate with a term $1/2 \log v$. Thus $v \downarrow 0$ on compact $q$-sets can be cut off at an arbitrarily large cost on the scale $M$. At large $q$, confinement gives $H_M/M \geq cq - C - |h|\sqrt{q}$. The radial entropy grows only like $1/2 \log q$, so that this tail can also be cut off with arbitrarily large cost. On the remaining compact set, local uniform convergence gives the Laplace upper bound, and an open neighborhood of any minimizing point gives the lower bound. This proves (11). For a fixed radius the same argument integrates only over $m$, with $v = q_* - m^2$.

## A.2 The finite-particle Bose limit

For the canonical partition functions $Z_{M,N}$, all coefficients are positive and

$$\Xi_M(z) = \sum_{N \geq 0} z^N Z_{M,N} = \prod_{i=1}^{M} \left(1 - ze^{-\lambda_{M,i}/T}\right)^{-1}, \quad 0 < z < 1. \tag{43}$$

Write $P(z) = \lim M^{-1} \log \Xi_M(z)$, which exists for $z < 1$ because the logarithmic integrand is bounded and continuous. Taking $N = \lfloor M\rho \rfloor$ gives the upper rate bound

$$\underset{M}{\mathrm{limsup}}\, M^{-1} \log Z_{M,\lfloor M\rho \rfloor} \leq \inf_{0<z<1} \{P(z) - \rho \log z\}. \tag{44}$$

For the lower bound take $z_0 < 1$ whose mean bulk density $\bar{\rho}(z_0)$ is below $\rho$. Under the independent geometric laws defined by (43), the total count has variance $O(M)$. A window of width $M^{3/4}$ about its finite-volume mean has probability tending to one. Some integer $k_M$ in the window therefore has probability bounded below by a power of $M^{-1}$; also $k_M/M \to \bar{\rho}(z_0)$. The exact probability identity gives the lower rate $P(z_0) - \bar{\rho}(z_0)\log z_0$ for the corresponding coefficients. Eventually $k_M \leq \lfloor M\rho \rfloor$. Occupying one zero mode with the difference injects configurations into the required particle-number sector and preserves their weights. Hence that same lower rate holds for $Z_{M,\lfloor M\rho \rfloor}$.

If the optimal fugacity is interior, let $z_0$ approach it from below. If it is 1, let $z_0 \uparrow 1$. Integrability of $\log\lambda$ ensures $P(1)$ is finite, and $\bar{\rho}(z_0)$ is bounded by the saturated density in this second case. These limits match the upper rate. With $z = e^{-r/T}$ they give (15).

# B Positive spectral obstruction for the Bessel power

The multiplication obstruction in Section 6.3 rules out a full convolution semigroup. A stronger statement holds for the specific nearest-neighbor heat trace.

**Proposition B.1 (No positive measure for a noninteger Bessel power).**

*For every positive noninteger $D$, the function $e^{-2Ds}I_0(2s)^D$ on $s > 0$ cannot be the Laplace transform of a finite positive measure on $[0, \infty)$.*

*Proof.* Assume a positive measure exists. The proposed transform is analytic near zero, using the branch equal to one at zero. For each derivative, monotone convergence as real $s \downarrow 0$ identifies its signed limit with the corresponding moment of the measure. Cauchy’s estimate on a small disk then bounds the $j$th moment by $Cj!\,b^{-j}$ for some $b > 0$. Summing the resulting moment series shows that the measure has an exponential moment at any $0 < a < b$. Hence its Laplace transform $H(z)$ is holomorphic in a half-plane $\Re z > -a$.

Put $B(z) = I_0(2z)$. On the positive real axis and hence in the half-plane by the identity theorem,

$$B(z)H'(z) = D[B'(z) - 2B(z)]H(z). \tag{45}$$

The identity between $I_0$ and $J_0$ gives a simple imaginary-axis zero $z_0$ of $B$ [17]. If the vanishing order of $H$ at $z_0$ is $j$, comparison of leading terms in (45) gives $j = D$. The order of a zero of a nonzero holomorphic function is an integer.

$\square$

A rational check at $D = 5/2$ avoids complex zeros. The coefficient of $s^{20}$ in $I_0(2s)^{5/2}$ is $-1137337/658409472000$. Under a positive spectral representation it would equal $\int (\lambda - 5)^{20}\mathrm{d}\nu(\lambda)/20!$. The coefficient is computed by the binomial expansion of $\sum_{j \geq 0} s^{2j}/(j!)^2$.

# C Formulas for the figures and numerical checks

## C.1 Classical compact-band example

For (39) define $J_k^* = \int_0^\infty e^{-(p-2)t}(1 + re^t)^{-k}\,\mathrm{d}t$, obtained by $\lambda = e^{-t}$. The two resolvent quantities are

$$\Delta_D(r)/r = wpJ_1^* + \frac{1-w}{\lambda_0(\lambda_0+r)}, \qquad I_{2,D}(r) = wpJ_2^* + \frac{1-w}{(\lambda_0+r)^2}. \tag{46}$$

One can differentiate the quadrature at fixed $r$ by inserting $(1 - pt)/2$ in place of $p$. With $q_* = 1$, $q(r) = 1 + \gamma r$, and $T_c = 1/G_D(0)$, the temperature follows directly from (25). The normalized derivative is evaluated from the exact implicit derivative

$$(\partial_D)_\theta \log X_{\mathrm{S}} = \frac{(1+\theta)T_c{}'\Delta_D(r) + T\,\partial_D\Delta_D(r)}{r\left[\gamma + TI_{2,D}(r)\right]}. \tag{47}$$

## C.2 Continuum Bose comparison

Let $z = r/T$, $p = D/2$, and use density one in the normalization $K_D(s) = s^{-p}$. Set

$$
\begin{aligned}
Q(p,z) &= \zeta(p) - \mathrm{Li}_p(e^{-z}), \\
A_\theta(p) &= \zeta(p)[1 - (1+\theta)^{-p}].
\end{aligned}
\tag{48}
$$

The state has $Q = A_\theta$, $T = (1+\theta)\zeta(p)^{-1/p}$ and $X_{\mathrm{B}} = T^{p-1}\mathrm{Li}_{p-1}(e^{-z})$. Differentiating the equality at fixed $\theta$ gives

$$
\left(\partial_p z\right)_\theta = \frac{A_\theta{}'(p) - \left(\partial_p Q\right)_z}{\mathrm{Li}_{p-1}(e^{-z})}. \tag{49}
$$

This identity and $\partial_D = 1/2\,\partial_p$ suffice to compute the normal dimension response without replacing the polylogarithm by its asymptotic expansion. At finite mass the screened responses are obtained by the exact algebra in (38).

### C.3 Matched-spectrum comparison in Figure 1

Use the same normalized unit band for the zero-field hard spherical model and the ideal Bose gas, with $q_* = \rho = k_B = 1$. With $p = D/2$, the spectrum and its inverse moments are

$$
\mathrm{d}\nu_D(\lambda) = p\lambda^{p-1}\mathbf{1}_{(0,1)}(\lambda)\,\mathrm{d}\lambda, \qquad \int \lambda^{-j}\,\mathrm{d}\nu_D(\lambda) = \frac{p}{p-j} \quad (p > j).
$$

The integral diverges for $p \leq j$. For $p > 1$, (17) gives $T_c^{\mathrm{S}} = (p-1)/p$ and $m^2 = \left[1 - T/T_c^{\mathrm{S}}\right]_+$, where $[x]_+ = \max(x, 0)$. In the gas, $T_c^{\mathrm{B}}$ solves $\rho_c\left(T_c^{\mathrm{B}}, D\right) = 1$ with $\rho_c$ from (18), and $N_0/N = [1 - \rho_c(T, D)]_+$. The Bose occupation obeys $1/(\exp(\lambda/T) - 1) < T/\lambda$, so $T_c^{\mathrm{B}} > T_c^{\mathrm{S}}$ in this normalization. At the selected temperature $T = 0.40$, these conditions give the onsets of order at $D \simeq 2.81$ for the gas and $D = 10/3$ for the spherical model.

For the heat capacities, let $n(\lambda, T) = \left(e^{\lambda/T} - 1\right)^{-1}$ and $A_j(T) = T^{-2}\int \lambda^j n(1+n)\,\mathrm{d}\nu_D$. Then $\partial_T \rho_c = A_1$ and $X_{\mathrm{B}} = TA_0$. At $p > 2$, (33) yields the jumps in units of $k_B$

$$
\Delta c_{\mathrm{S}} = \frac{p(p-2)}{2(p-1)^2}, \qquad \Delta c_{\mathrm{B}} = \frac{A_1\left(T_c^{\mathrm{B}}\right)^2}{A_0\left(T_c^{\mathrm{B}}\right)}.
$$

The two jumps vanish for $1 < p \leq 2$ because the second inverse moment diverges. For $p \leq 1$ neither model has a positive transition temperature. For numerical quadrature, factor out $\lambda^{p-2}$ in $\rho_c$ and $\lambda^{p+j-3}$ in $A_j$. The smooth factors that remain have finite limits at the lower band edge. The ideal-gas heat-capacity calculation is consistent with the usual density-constraint derivation [18].